\documentclass[twocolumn,notitlepage,prl,superscriptaddress,longbibliography]{revtex4-2}
\usepackage{amsfonts}
\usepackage{textcomp}
\usepackage{times}
\usepackage{graphicx}
\usepackage{float}
\usepackage{latexsym,amsmath,amssymb,bm,euscript}
\usepackage{color}
\usepackage{subfigure}
\usepackage{epstopdf}
\usepackage[colorlinks=true,linkcolor=blue,citecolor=blue]{hyperref}
\usepackage{soul}
\usepackage[normalem]{ulem}
\usepackage{mathrsfs}
\usepackage{amsmath}
\usepackage{xspace}
\usepackage{natbib}
\usepackage{ulem}
\usepackage{etoolbox}
\usepackage{tikz}
\usepackage{physics}
\usepackage{chemformula}
\usepackage{natbib}
\usepackage{tikz}
\usepackage{makecell} 

\def\dto{\ch{Dy_2Ti_2O_7}\xspace}
\def\hto{\ch{Ho_2Ti_2O_7}\xspace}

\begin{document}
\title{Monopole Spin Current and Supercritical Spin Seebeck Effect in Spin Ice}

\author{Enze Lv}
\thanks{These authors contributed equally to this work.}
\affiliation{Institute of Theoretical Physics, Chinese Academy of Sciences, Beijing 100190, China}
\affiliation{School of Physical Sciences, University of Chinese Academy of Sciences, Beijing 100049, China}

\author{Yuan Gao}
\thanks{These authors contributed equally to this work.}
\affiliation{Institute of Theoretical Physics, Chinese Academy of Sciences, Beijing 100190, China}


\author{Wei Li}
\email{w.li@itp.ac.cn}
\affiliation{Institute of Theoretical Physics, Chinese Academy of Sciences, Beijing 100190, China}

\begin{abstract}
Spin ice compounds host magnetic monopoles as fractionalized excitations, yet resolving their distinct contributions to spin current remains an open challenge. Recent spin Seebeck effect measurements on the spin-ice compound \dto\ have revealed intriguing spin current signals~\cite{Tang2026arXiv}, whose microscopic origins and possible connection to fractional excitations remain to be investigated. Here, we develop an exact many-body approach for computing the spin Seebeck response of spin ice within linear response theory. Applied to \dto, our approach reproduces the experimentally observed double-peak structure and intermediate-field negative spin currents, attributing the low-field sign reversal to free magnetic monopoles. Above the critical endpoint in the spin-ice phase diagram, we predict a supercritical scaling of the spin current, and reveal a Widom line with a power law governed by the 3D Ising exponents $\beta+\gamma\simeq1.563$. Our results establish the spin current as a sensitive probe of fractional excitations and demonstrate supercritical scaling behaviors in spin transport phenomena.
\end{abstract}
\maketitle

\textit{Introduction.---}
In quantum matter, fractionalization constitutes an intriguing phenomenon where elementary quantum numbers can be divided among exotic emergent quasiparticles, giving rise to novel physical consequences~\cite{Tsui1982PRL, Laughlin1983PRL, Balents2010, Broholm2020, Kitaev2006AP, Han2012Nature, Hirobe2017NaturePhysics}. Not limited to quantum systems, fractionalization can also arise from classical local constraints. Spin ice, as a paradigmatic example, hosts topological order and fractional excitations on the three-dimensional (3D) pyrochlore lattice~\cite{Steven2001Science, Castelnovo2012ARCMP}. In Ising spin-ice magnets such as \dto~\cite{Ramirez1999Nature} and \hto~\cite{Harris1997PRL}, geometric frustration enforces the ice rule, i.e., two spins in and two out of every tetrahedron, giving rise to a macroscopically degenerate ground-state manifold with Pauling's residual entropy~\cite{Blote1969Physica, Siddharthan1999PRL, denHertog2000PRL, Isakov2005PRL, Melko2004JPCM}. This local constraint can translate into Gauss's law of an emergent U(1) gauge field and yields a 3D Coulomb phase~\cite{Isakov2004PRL, Fennell2009Science, Henley2010ARCMP}. Ice-rule defects fractionalize into deconfined magnetic monopoles, connected by tensionless Dirac strings and interacting through a long-range Coulomb potential~\cite{Castel2008Nature, Morris2009Science, Castelnovo2011PRB, Kadowaki2009JPSJ}. Monopoles carry nonzero magnetic moments, and thus give rise to distinctive thermodynamic and transport phenomena, including the field-driven liquid-gas transitions~\cite{Sakakibara2003PRL, Castel2008Nature}, Dirac-string dynamics~\cite{Jaubert2009NP} and the magnetic charge current~\cite{Bramwell2009Nature}; nevertheless, the monopole-mediated spin transport and its microscopic mechanisms remain to be investigated.

Very recently, spin Seebeck effect (SSE) measurements have been performed on \dto\ under magnetic fields along the [111] direction~\cite{Tang2026arXiv}. The observed spin current signals exhibit intriguing low-temperature features, including a double-peak structure and two sign reversals, thereby motivating a many-body microscopic description of this response. A single-tetrahedron linear-response description has been proposed; however, it leaves the intermediate negative-current region and two sign reversals unexplained~\cite{Tang2026arXiv}.  It thus raises two key questions: whether an exact microscopic description can account for these features, and to what extent the observed signals reflect monopole spin transport.

\begin{figure*}[t!]
\centering
\includegraphics[width=1\linewidth]{ 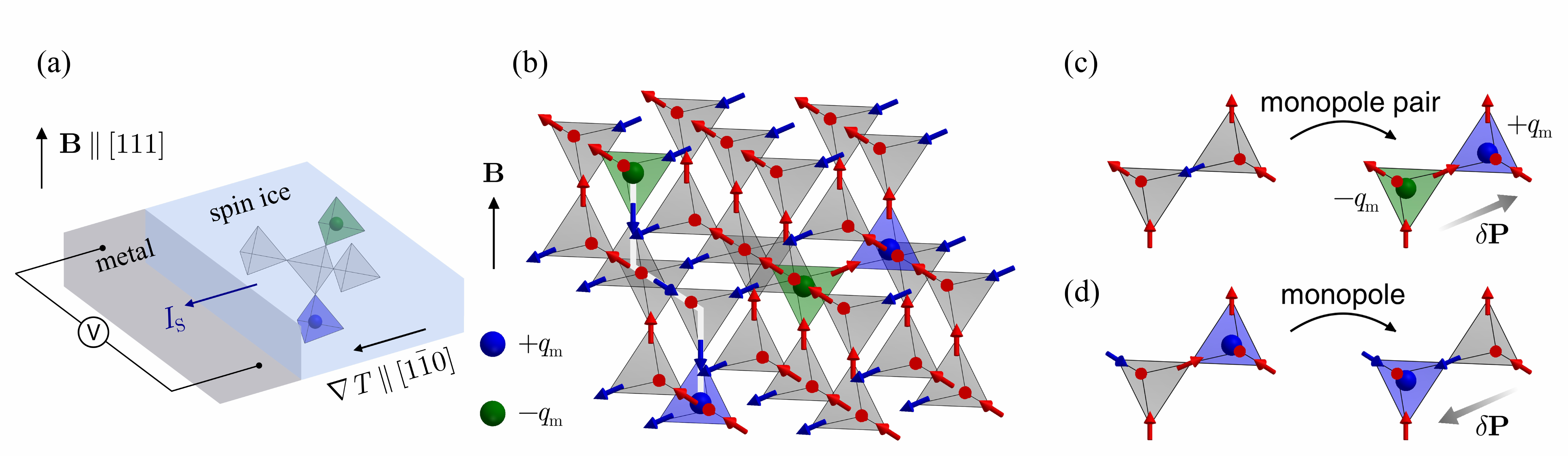}
\caption{
(a) Schematic diagram of the spin Seebeck effect. Under a magnetic field $B\parallel [111]$, a temperature gradient $\nabla T\parallel [1\bar{1}0]$ drives a spin current $I_{\rm S}$ from the spin-ice magnet \dto into the adjacent metal Pt, where the strong spin-orbit coupling converts the spin current into a measurable voltage $V_{\rm SSE}$ via the inverse spin Hall effect. 
(b) Monopole excitations on the kagome-ice background under a [111] magnetic field. Red (blue) arrows denote spins with [111] component aligned (anti-aligned) with the field. The blue and green spheres represent a monopole (a 3-in-1-out defect in a tetrahedron carrying magnetic charge $+q_{\rm m}$) and an antimonopole (a 1-in-3-out defect carrying $-q_{\rm m}$), respectively. The white line connecting a monopole and an antimonopole represents the Dirac string.
(c,d) Low-energy excitations in the monopole representation. (c) With no monopoles, the low-energy excitation involves creating a monopole-antimonopole pair, producing a polarization change $\delta {\bf P}$ along the field, whose magnitude is $\abs{\delta {\bf P}} = q_{\rm m}a_{\rm d}$ with $a_{\rm d}$ the nearest-neighbor distance between tetrahedron centers. The reverse process annihilates the pair, equivalently creating a monopole-hole pair. (d) With one nearby monopole existing, the low-energy excitation involves moving it to an adjacent tetrahedron with the polarization change $\delta {\bf P}$ against the field.
}
\label{fig1}
\end{figure*}

\begin{figure*}[t!]
\centering
\includegraphics[width=1.0\linewidth]{ 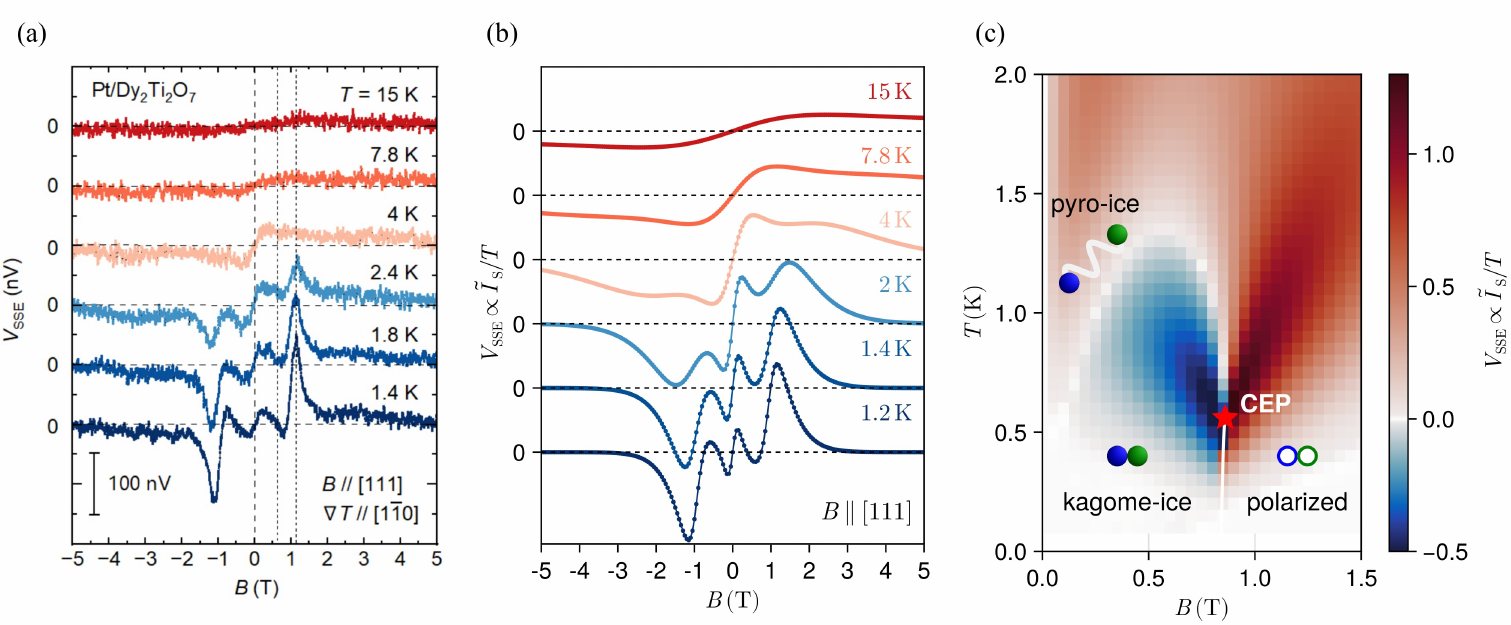}
\caption{(a) Experimental spin Seebeck voltage $V_{\rm SSE}$ measured on \dto by Tang {\it et al.}~\cite{Tang2026arXiv}, with the magnetic field applied along [111] and the thermal gradient along $[1\bar{1}0]$, at temperatures $T=15$, $7.8$, $4$, $2.4$, $1.8$ and $1.4$~K. 
(b) Calculated spin Seebeck voltage $V_{\rm SSE}\propto \tilde{I}_{\rm S}/T$ at temperatures $T=15$, $7.8$, $4$, $2$, $1.4$ and $1.2$~K. 
(c) Color map of $V_{\rm SSE}$ in the $B$-$T$ plane. The red star marks the emergent critical endpoint (CEP) located at $(T_{\rm c}, B_{\rm c})\simeq (0.55~{\rm K}, 0.86~{\rm T})$, and the white line denotes the first-order metamagnetic transition line. Cartoons illustrate the low-energy excitations in different regimes: free monopoles with Dirac strings in the 3D pyrochlore ice, monopole-antimonopole pair in the 2D kagome ice, and hole pair in the polarized phase.}
\label{fig2}
\end{figure*}

In this work, we develop an exact many-body approach for computing the SSE in spin ice. The spin currents are obtained in closed form as a thermal average over equilibrium spin configurations, rendering the calculation exact within linear response theory. For \dto\ under a [111] magnetic field, our calculations quantitatively reproduce the experimental double-peak structure and two low-temperature sign reversals. Decomposing the spin current into monopole, monopole-pair, and hole-pair channels clarifies the microscopic origin. Near the critical endpoint (CEP) of the ``liquid-gas" transition line in the $B$-$T$ phase diagram [Fig.~\ref{fig2}(c)], the spin current becomes dominated by monopole-pair and hole-pair excitations, which carry negative and positive spin currents, respectively. We predict that their competition gives rise to a sign-reversal line that obeys a universal supercritical scaling law with the 3D Ising critical exponent $\beta+\gamma\simeq1.563$ and is reminiscent of the Widom line in the phase diagram of water~\cite{luo2014, li2024supfluid}. As the field is ramped down through the intermediate-field kagome-ice regime, the negative spin current turns positive again, reflecting the contribution of free monopoles. Our results establish the spin current as a sensitive probe of fractional monopoles and supercritical phenomena in spin ice.

\textit{Spin Seebeck response in spin ice.---}
In the SSE setup [Fig.~\ref{fig1}(a)], a temperature gradient drives a spin current from the magnetic insulator \dto\ into an adjacent metal, where the inverse spin Hall effect converts the spin current into a measurable voltage $V_{\rm SSE}$~\cite{Uchida2008Nature,Uchida2010NatureMaterials,Adachi2013RPP}. The spin-ice insulator \dto\ at temperature $T_{\rm s}$ contacts the adjacent metal at a higher temperature $T_{\rm m}$, maintaining an interfacial temperature difference $\delta T_{\rm int} \equiv T_{\rm m} - T_{\rm s}$. This difference drives an interfacial spin current $I_{\rm S} = \mathcal{A}\,\tilde{I}_{\rm S}\,\delta T_{\rm int}$ into the heavy metal, with $\mathcal{A}$ an interface-dependent prefactor~\cite{Adachi2011PRB,Adachi2013RPP,Gao2025SSE}. For comparison with experiments, $\delta T_{\rm int}\propto1/T$ in the steady-state heat-flow model, yielding $V_{\rm SSE}\propto\tilde{I}_{\rm S}\,\delta T_{\rm int}\propto\tilde{I}_{\rm S}/T$~\cite{Tang2026arXiv,Ryzhkin2005JETP,Castelnovo2011PRB}.

Therefore, the key quantity of interest is the normalized spin current $\tilde{I}_{\rm S}$. Within the nonequilibrium Green's function formalism, $\tilde{I}_{\rm S}$ can be expressed as~\cite{Adachi2011PRB, Hirobe2017NaturePhysics, Hirobe2019PRL, Masuda2024JPSJ, Gao2025SSE},
\begin{equation} 
\tilde{I}_{\rm S} = \int_{-\infty}^{\infty} {\rm d}\omega\, k^2(\omega/T)\, {\rm Im}\chi^{-+}_{\rm loc}(\omega),
\label{Eq2}
\end{equation}
with $k(x) = x/\sinh(x/2)$ the kernel function and $\chi^{-+}_{\rm loc}(\omega) = -i\int_{0}^{\infty}{\rm d}t\, e^{i\omega t} \langle [\sigma_j^-(t), \sigma_j^+] \rangle_T$ the local dynamical susceptibility at temperature $T$. In general, $\chi^{-+}_{\rm loc}(\omega)$ involves quantum many-body dynamics and usually is very challenging to compute.

For spin ice, however, the spin current can be obtained in closed form. We consider the dipolar spin ice model on the pyrochlore lattice~\cite{Siddharthan1999PRL,denHertog2000PRL},
\begin{equation}
    \begin{split}
        H & = D \sum_{i<j} \frac{\hat{e}_i\cdot \hat{e}_j - 3(\hat{e}_i\cdot {\hat{r}_{ij}})(\hat{e}_j\cdot {\hat{r}_{ij}})}{|{\textbf r_{ij}}|^3} \sigma_i^z \sigma_j^z \\
          & + J_{\rm ex} \sum_{\langle i j \rangle} (\hat{e}_i\cdot \hat{e}_j) \sigma_i^z \sigma_j^z - \mu_{\rm Dy^{3+}} \sum_{i} ({\textbf B} \cdot \hat{e}_i) \sigma_i^z, 
    \end{split}
    \label{Eq1}
\end{equation}
which contains long-range dipolar ($D$), nearest-neighbor superexchange ($J_{\rm ex}$), and Zeeman terms with a local moment $\mu_{\rm Dy^{3+}}\simeq 10\mu_{\rm B}$. $|\mathbf r_{ij}|$ is measured in units of the pyrochlore nearest-neighbor spin distance. The unit vector $\hat{e}_i$ specifies the local Ising axis at site $i$ satisfying $\hat{e}_i \cdot \hat{e}_j = -1/3$ for the nearest-neighbor bond, and $\sigma_i^z=\pm1$ is the corresponding Ising variable. For \dto, we use the widely accepted parameter set $D\simeq 1.41~{\rm K}$, and $J_{\rm ex}\simeq 3.72~{\rm K}$~\cite{denHertog2000PRL, Jaubert2009NP, Castel2008Nature, Hamp2015PRB}.

The simplification in computing $\tilde{I}_{\rm S}$ of spin ice is rooted in the fact that its Hamiltonian Eq.~\eqref{Eq1} contains only $\sigma^z$ operators, so that every spin configuration is an energy eigenstate. The commutation relation $[\sigma_i^-, \sigma_i^z] = 2\sigma_i^-$ therefore yields the closed-form time evolution of $\sigma_j^-$, $e^{iHt} \sigma_j^- e^{-iHt} = e^{i \delta\!E_j t}\, \sigma_j^-$, where $\delta\!E_j = E(\cdots, -\sigma_j^z, \cdots)-E(\cdots, \sigma_j^z, \cdots)$ is the energy cost of flipping $\sigma_j^z$ in a given spin configuration. The local dynamical susceptibility thus reads
$\chi_{\rm loc}^{-+}(\omega) = -i\int_0^{\infty} {\rm d} t\, e^{i\omega t} \big\langle e^{i\delta\!E_j t} [\sigma_j^- ,\sigma_j^+] \big\rangle_T = i\int_0^{\infty} {\rm d} t\, e^{i \omega t} \big\langle e^{i \delta\!E_j t}\, \sigma_j^z \big\rangle_T$, and substitution into Eq.~\eqref{Eq2} yields the normalized spin current
\begin{equation}
    \begin{split}
    \tilde{I}_{\rm S} & = \frac{\pi}{N} \sum_{i} p_i \big\langle k^2(\delta\!E_i / T)\, \sigma_i^z \big\rangle_T, 
    \end{split}
    \label{Eq3}
\end{equation}
where $p_i = \hat{e}_i \cdot \hat{e}_{\rm [111]}$ projects the local spin current onto the [111] direction. Within each configuration, $k^2(\delta\!E_i / T)$ is always positive and thus the sign of the local spin current is set by $p_i\sigma_i^z$, i.e., the orientation of the spin relative to the magnetic field. Specifically, we perform Monte Carlo simulations to calculate $\tilde{I}_{\rm S}$ on systems of $N = 16\times 12^3 = 27,648$ spins. Since the spin-flip energies $\delta\!E_i$ are evaluated in the Monte Carlo updates anyway, the spin current in Eq.~\eqref{Eq3} is obtained conveniently from equilibrium sampling.

\textit{Double peaks and two sign reversals of the spin current.---}
Figure~\ref{fig2}(a) presents the experimental data of Tang \textit{et al.}~\cite{Tang2026arXiv} on \dto, measured at several fixed temperatures as the magnetic field is swept along [111]. The spin Seebeck response is odd in field, so we focus on the positive-field branch throughout the following discussion. Above $4$~K, the SSE voltage $V_{\rm SSE}$ exhibits a broad single peak in the paramagnetic phase. Upon cooling below $4$~K, it splits into two peaks at about $0.2$~T and $1.1$~T. The latter is substantially sharper than the former. At $1.4$~K, the high-field peak is further enhanced, and an intermediate negative-signal region develops between the two peaks, producing two sign reversals---a key feature that cannot be captured by single-tetrahedron calculations~\cite{Tang2026arXiv}. In Fig.~\ref{fig2}(b), the calculated $V_{\rm SSE}\propto\tilde{I}_{\rm S}/T$ closely reproduces this experimental evolution, with no fine-tuning of the model parameters. In particular, at sufficiently low temperature ($1.2$~K), a negative spin-current regime emerges at intermediate fields above $0.5$~T. The slight temperature offsets relative to experiment may originate from the model parameters, the linear-response approximation, and other experimental factors not accounted for.

Spin Seebeck response in Fig.~\ref{fig2}(c) maps the $B$-$T$ phase diagram of the spin ice \dto. At zero field, the ground state satisfies the 2-in-2-out ice rule and is macroscopically degenerate, with monopoles as its elementary excitations [Fig.~\ref{fig1}(b)]. A [111] magnetic field polarizes the apical spins first and drives the system into kagome ice, where each plane obeys the kagome ice rule. At finite temperatures, most triangles adopt an ``up-up-down'' spin configuration, except at the sites of monopole excitations [Fig.~\ref{fig1}(b)]. Further increasing the field drives a first-order metamagnetic transition to the polarized phase, with the transition line terminating at a CEP [red star in Fig.~\ref{fig2}(c)], located at $(T_{\rm c}, B_{\rm c})\simeq (0.55~{\rm K}, 0.86~{\rm T})$~\cite{Castel2008Nature}. In the polarized phase, all spins align with the field, producing an alternating arrangement of 3-in-1-out and 1-in-3-out tetrahedra. Free monopoles, defined here as monopoles with no other monopoles on their nearest-neighbor tetrahedra, are thus suppressed (see Fig.~\ref{figm1} in Appendix).

The spin current changes sign across these regimes---positive in spin ice, negative in kagome ice, and positive again in the polarized phase. The first, low-field sign reversal marks the dimensional crossover from 3D pyrochlore ice to 2D kagome ice, where the free monopoles bind into pairs; whereas the second, high-field sign reversal tracks the first-order line separating the kagome-ice and polarized phases and extends upward from the CEP into the supercritical regime.

\begin{figure}[t!]
\centering
\includegraphics[width=0.9\linewidth]{ 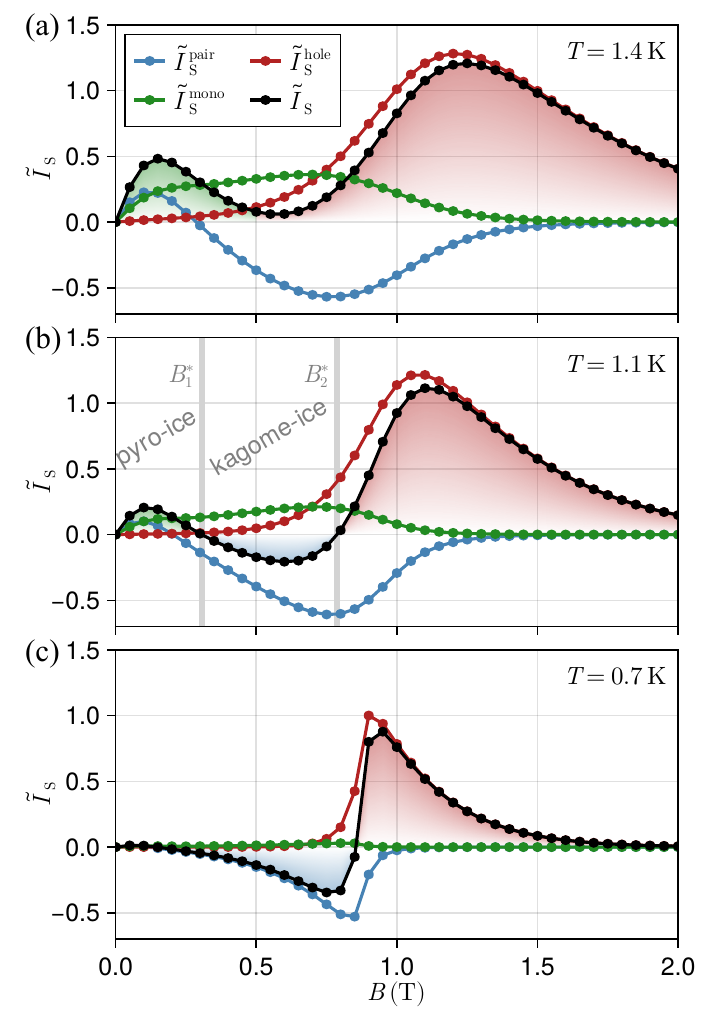}
\caption{Channel decomposition of $\tilde{I}_{\rm S}$. Its decomposition into the pair channel $\tilde{I}_{\rm S}^{\rm pair}$, the hole channel $\tilde{I}_{\rm S}^{\rm hole}$ and the monopole channel $\tilde{I}_{\rm S}^{\rm mono}$ is shown for (a) $T=1.4$~K, (b) $1.1$~K, and (c) $0.7$~K.
The vertical gray lines in panel (b) mark the two sign-reversal fields, $B^{*}_1\simeq 0.3$~T and $B^{*}_2\simeq0.8$~T, separating 3D pyrochlore and 2D kagome ice regimes.}
\label{fig3}
\end{figure}

\textit{Monopole spin current.---}
Since the excitations breaking the ice rule can be mapped onto magnetic monopoles, the spin current admits a convenient description in terms of these fractionalized excitations (see Appendix for details). Neglecting doubly occupied tetrahedra, we rewrite Eq.~\eqref{Eq3} as
\begin{equation}
    \tilde{I}_{\rm S} \approx -\frac{\pi}{Nq_{\rm m}a_{\rm d}}\sum_i
\big\langle k^2(\delta\!E_i/T)\,\hat{e}_{\rm [111]}\cdot\delta{\bf P}_i\big\rangle_{T},
\label{Eq4}
\end{equation}
where $\hat{e}_{\rm [111]}$ is the [111] direction, $q_{\rm m}>0$ is the unit magnetic charge [see Fig.~\ref{fig1}(b)], and $a_{\rm d}$ denotes the nearest-neighbor distance of the diamond lattice formed by the tetrahedron centers. The total magnetic polarization is ${\bf P}\equiv\sum_t q_t{\bf r}_t$, with $q_t\in\{0,\pm q_{\rm m}\}$ the magnetic charge and ${\bf r}_t$ the position vector of the tetrahedron $t$. Flipping a spin $\sigma_i^z$ along its local Ising axis modifies the monopole configuration, with an associated energy cost $\delta\!E_i$ and polarization change $\delta{\bf P}_i$ [see Figs.~\ref{fig1}(c,d)]. An antiparallel $\delta{\bf P}_i$ yields $\hat{e}_{\rm [111]}\cdot\delta{\bf P}_i<0$ and hence a positive contribution to the spin current, whereas a parallel $\delta{\bf P}_i$ gives a negative contribution.

The polarization changes in Eq.~\eqref{Eq4} fall into three channels: (i) the \emph{pair channel} $\tilde{I}_{\rm S}^{\rm pair}$, in which both adjacent tetrahedra initially obey the ice rule and the spin flip creates a monopole-antimonopole pair [see Fig.~\ref{fig1}(c)]; (ii) the \emph{hole-pair channel} $\tilde{I}_{\rm S}^{\rm hole}$, in which both adjacent tetrahedra are charged and the flip annihilates the pair---equivalently, creating a hole pair [the reverse process in Fig.~\ref{fig1}(c)]; and (iii) the \emph{monopole channel} $\tilde{I}_{\rm S}^{\rm mono}$, in which one adjacent tetrahedron is already charged and the flip changes the location of the monopole [see Fig.~\ref{fig1}(d)]. All cases of these three channels are presented in Fig.~\ref{figm3} of Appendix.

Figure~\ref{fig3} confirms this picture by resolving $\tilde{I}_{\rm S}$ into its three dominant channels. The monopole and hole channels both yield positive currents but dominate in different field regimes [Fig.~\ref{fig3}(a)], whereas the pair channel gives a strong negative contribution at intermediate fields [Fig.~\ref{fig3}(b)]. Their competition produces a sign reversal at $B_1^*$ from a positive current carried by free monopoles in 3D pyrochlore ice to a negative current in 2D kagome ice [Fig.~\ref{fig3}(b)], where the monopoles bind into pairs. The sign reversal at $B_2^*$ reflects the balance between the negative pair and positive hole-pair contributions. Near the CEP ($T_{\rm c}\simeq0.55$~K), these two channels dominate and generate the pronounced dip-peak structure [Fig.~\ref{fig3}(c)], while the monopole contribution is negligible. Below $T_{\rm c}$, the spin current, like the magnetization, exhibits a discontinuous jump at the metamagnetic transition between the kagome ice and the polarized phase (see Fig.~\ref{figm2} in Appendix).

\begin{figure}[]
\centering
\includegraphics[width=1.0\linewidth]{ 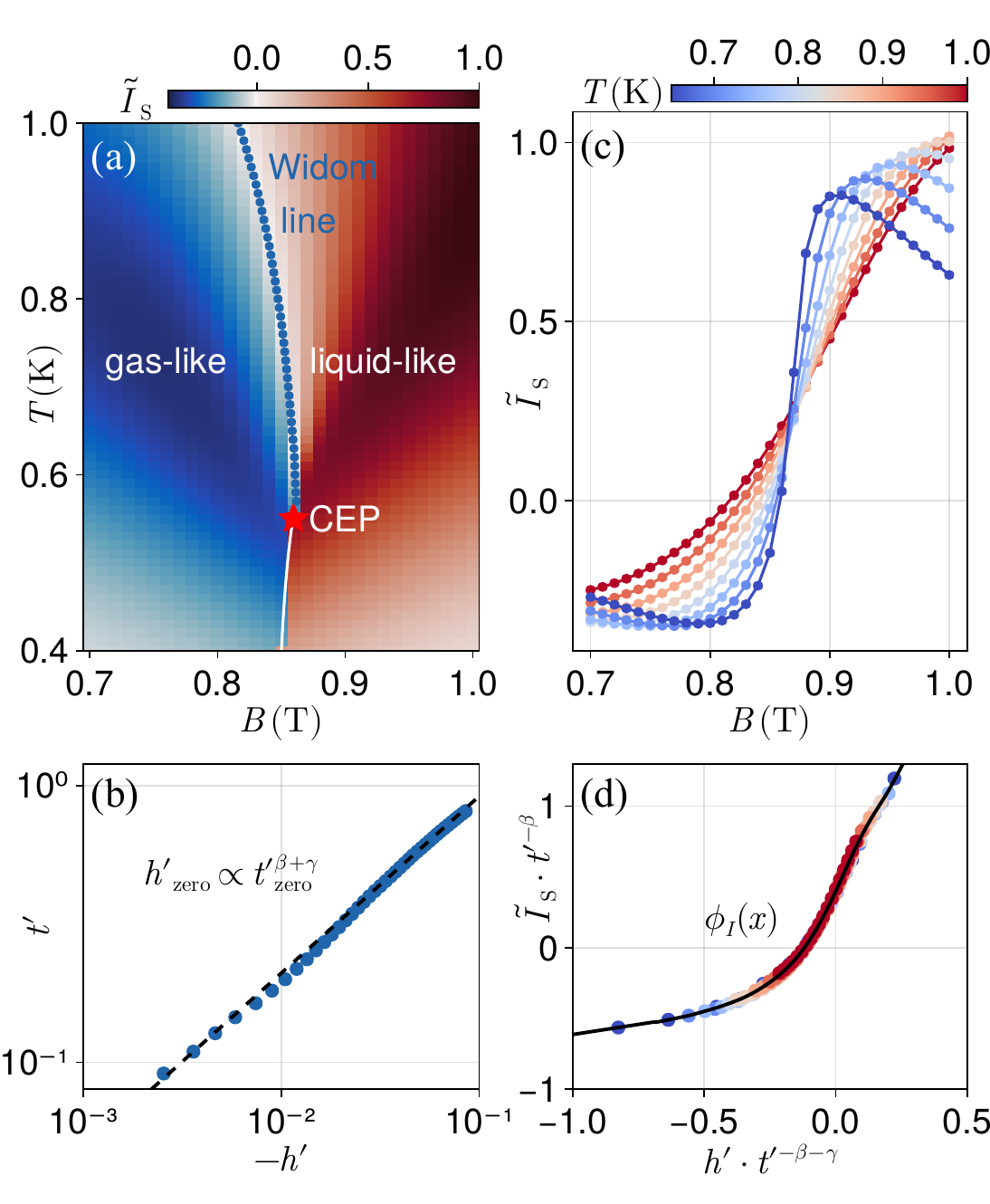}
\caption{(a) Color map of $\tilde{I}_{\rm S}$, the red star denotes the CEP, and the Widom line with $\tilde{I}_{\rm S}=0$ separates the gas- and liquid-like states in the supercritical regime.
(b) Log-log plot of the Widom line, where  $t'$ and $h'$ are linear combinations of $t\equiv (T-T_{\rm c})/T_{\rm c}$ and $h\equiv (B-B_{\rm c})/B_{\rm c}$ (see Appendix for details). The dashed line illustrates the supercritical scaling law ${h'}_{\rm zero}\propto {t'}_{\rm zero}^{\beta+\gamma}$ with $\beta+\gamma\simeq 1.563$ the 3D Ising critical exponent.
(c) Field dependence of $\tilde{I}_{\rm S}$ for $T=0.65$~K to $1.0$~K, and (d) collapse of these curves onto the universal scaling function $\phi_I(x\equiv h' t'^{-\beta-\gamma})$.
}
\label{fig4}
\end{figure}

\textit{Supercritical SSE with universal scaling.---}
Above the CEP, the system enters a supercritical phase, in which thermodynamic quantities exhibit universal behavior and supercritical scaling laws~\cite{li2024supfluid,Liu2026PRL,Lv2025qsr}. Figure~\ref{fig4}(a) illustrates the spin current near the CEP, where a peak-dip structure emerges alongside a sign-reversal line. The sign-reversal line obeys a supercritical scaling law ${h'}_{\rm zero}\propto {t'}_{\rm zero}^{\beta+\gamma}$ [Fig.~\ref{fig4}(b)], with $\beta+\gamma\simeq 1.563$ the critical exponents of the 3D Ising universality class. Detailed data at temperatures $T=0.65$--$1.0$~K [Fig.~\ref{fig4}(c)] show that the peak-dip structure becomes sharper upon cooling toward the CEP. Because the first-order transition line is slightly tilted, we adopt mixed scaling fields $t'$ and $h'$, which are linear combinations of the bare reduced temperature $t=(T-T_{\rm c})/T_{\rm c}$ and reduced field $h=(B-B_{\rm c})/B_{\rm c}$ as detailed in the Appendix.

With the mixed scaling fields, the spin-current data exhibit universal behavior near the CEP and can be collapsed onto a single curve $\phi_I(x)$ when plotted as $\tilde{I}_{\rm S}\,t'^{-\beta}$ versus $x\equiv h'\,t'^{-\beta-\gamma}$ [Fig.~\ref{fig4}(d)]. Specifically, the universal form of spin current reads
\begin{equation}
\tilde{I}_{\rm S}(B,T) = t'^{\beta} \phi_I\!\left(\,h'\, t'^{-\beta-\gamma}\right),
\label{Eq6}
\end{equation}
where $\phi_{I}(x)$ is the scaling function of $\tilde{I}_{\rm S}$, $\beta\simeq 0.326$ and $\gamma\simeq 1.237$ are 3D Ising critical exponents. According to Eq.~\eqref{Eq6}, the sign-reversal line can be derived from the zero condition $\phi_{I}(x_0)=0$, yielding the supercritical scaling law $h'_{\rm zero}=x_0 {t'}_{\rm zero}^{\beta+\gamma}$ observed in Fig.~\ref{fig4}(c). Moreover, the sign-reversal line of $\tilde{I}_{\rm S}$ marks the crossover between gas- and liquid-like supercritical fluids of monopoles and is thus identified with the Widom line~\cite{brazhkin2011,luo2014,li2024supfluid}.

\textit{Discussion and outlook.---}
In this work, we develop an exact many-body approach to compute the spin Seebeck response in spin ice magnets. It accounts quantitatively for the major experimental observations on \dto down to low temperature, including the double-peak structure and two sign reversals.  Remarkably, by decomposing the spin current into free-monopole, monopole-pair, and hole-pair channels, we identify the microscopic origins of its characteristic features.
Specifically, the sharp high-field peak is attributed primarily to hole-pair excitations and the negative intermediate-field response between $B_1^*$ and $B_2^*$ to monopole-pair contributions [Fig.~\ref{fig3}(b)]. In contrast, the low-field sign reversal at $B_1^*$ indicates the positive free-monopole contribution. The spin current changes from negative in 2D kagome ice to positive in 3D pyrochlore ice, where free magnetic monopoles dominate. This sign reversal thus provides a spin-transport signature of the fractional excitations in spin ice.

We highlight the supercritical SSE near the CEP, where softened monopole-pair and hole-pair excitations dominate the spin current, with a negligible contribution from monopoles. The competition between negative monopole-pair and positive hole-pair spin currents defines a sign-reversal Widom line. The Widom line separates two supercritical regimes, and is governed by the universal 3D Ising supercritical scaling law~\cite{brazhkin2011, luo2014, li2024supfluid}. Besides, the spin current itself also follows a universal scaling law, and the corresponding scaling function determined here awaits experimental verification. Moreover, because the supercritical SSE exhibits universal behavior and is insensitive to material details, we propose spin ice as a platform for spin-caloritronic thermometry down to sub-Kelvin temperatures. 

Furthermore, we expect that the spin-transport perspective developed for \dto can be extended to other frustrated Ising magnets. For example, the kagome-layered Ising compound \ch{Nd_3BWO_9}~\cite{AZ2025PRBL, Liu2026PRL} and related materials~\cite{Tian2020IC} merit further investigation, as they host frustrated Ising couplings and exhibit field-driven supercriticality. Moreover, our spin-current findings may also shed valuable light on quantum spin ice candidates, including \ch{Ce_2Zr_2O_7}~\cite{Gao2019NP,Gaudet2019PRL,Gao2025NP} and \ch{Pr_2Hf_2O_7}~\cite{Sibille2018NP,Sibille2016PRB}, which exhibit signatures of a 3D quantum spin liquid and emergent quantum electrodynamics. Another promising platform is \ch{Pr_2Zr_2O_7}~\cite{Kimura2013NC,Wen2017PRL,Tang2022NP}, which hosts a spin-orbital liquid state and a liquid-gas metamagnetic transition. In these systems, besides monopole spin currents, emergent photons and topological excitations may also render characteristic spin-current responses accessible to SSE measurements.


\begin{acknowledgments}
\textit{Acknowledgments.---}
The authors are grateful to Nan Tang for insightful discussions. This work was supported by the National Natural Science Foundation of China (Grant Nos.~12625408, 12534009, and 12447101), the National Key Projects for Research and Development of China (Grant No.~2024YFA1409200), the Strategic Priority Research Program of the Chinese Academy of Sciences (Grant No.~XDB1270100) and the Postdoctoral Fellowship Program and China Postdoctoral Science Foundation under Grant Number BX2026031. We thank HPC-ITP for technical support and the generous allocation of CPU time. 
\end{acknowledgments}

\bibliography{spinice.bib}


\clearpage
\newpage
\onecolumngrid
\begin{center}
\textbf{\large{Appendix}}
\end{center}
\twocolumngrid

\textit{Monopole representation of spin current.---}
In the dumbbell representation~\cite{Castel2008Nature}, each spin is replaced approximately by a pair of opposite magnetic charges on adjacent tetrahedron centers $t$ and $t'$, which form a diamond lattice with two sublattices $S_A$ and $S_B$. Writing $s_t=+1$ for $t\in S_A$ and $s_t=-1$ for $t\in S_B$, so that $s_t\sigma_i^z=+1$ ($-1$) denotes a spin pointing into (out of) the tetrahedron $t$, we then define the total magnetic charge of a tetrahedron as $q_t=(q_{\rm m}/2)\sum_{i\in t}s_t\sigma_i^z$, where $q_{\rm m}\equiv2\mu_{\rm Dy^{3+}}/a_{\rm d}>0$ is the unit magnetic charge. The spins are then replaced by magnetic monopoles located at the centers of the tetrahedra. A 3-in-1-out (3-out-1-in) tetrahedron therefore carries $q_t=q_{\rm m}$ ($-q_{\rm m}$), while 2-in-2-out and 4-in/4-out configurations carry $q_t=0$ and $\pm2q_{\rm m}$, respectively. Each spin flip transfers one monopole between the two tetrahedra $(q_t,q_{t'})\to(q_t\mp q_{\rm m},q_{t'}\pm q_{\rm m})$, and thereby conserves the total monopole charge $\sum_tq_t\equiv0$. Using $\sum_{i<j}\sigma_i^z\sigma_j^z=2(q_t^2/q_{\rm m}^2-1)$, we obtain the dumbbell Hamiltonian~\cite{Castel2008Nature, Castelnovo2011PRB, Castelnovo2012ARCMP}
\begin{equation}
H_{\rm ex}+H_{\rm dipolar}\simeq \frac{\varepsilon_0}{q_{\rm m}^2}\sum_t q_t^2+\frac{C}{q_{\rm m}^2}\sum_{t<t'}\frac{q_tq_{t'}}{r_{tt'}}\;.
\label{EqMonopoleHamiltonian}
\end{equation}
The first term originates from the nearest-neighbor interaction in Eq.~\eqref{Eq1}, with the onsite energy $\varepsilon_0=-\frac{2}{3}J_{\rm ex}+\frac{8}{3}\big(1+\sqrt{\frac{2}{3}}\big)D\simeq4.35$~K. The second term is the long-range monopole Coulomb interaction derived from $H_{\rm dipolar}$ with $C=4(2/3)^{3/2}D\simeq3.07$~K. $r_{tt'}$ is measured in units of $a_{\rm d}$. Once the apical spins are polarized by the [111] field, the Zeeman term can be represented using monopoles
\begin{equation}
H_{\rm Zeeman}=-2\nu N_{\rm tetra}-\frac{\nu}{q_{\rm m}}\sum_t s_t q_t \;.
\label{EqChargeZeeman}
\end{equation}
The first term is a constant energy shift with $N_{\rm tetra}$ the total number of tetrahedra, and the second term is the staggered chemical potential $\nu\equiv\mu_{\rm Dy^{3+}}B/3$.

Double occupancy costs energy $4\varepsilon_0$ per tetrahedron and is therefore negligible in the low-energy regime; therefore only the single-occupancy subspace $q_t\in\{0,\pm q_{\rm m}\}$ is considered in the dumbbell model. Figure~\ref{figm3} summarizes all single-spin-flip monopole channels considered here: monopole-pair creation $(0,0)\to(+q_{\rm m},-q_{\rm m})$ on a nearest-neighbor bond, its reverse process (hole-pair creation), and free-monopole hopping between neighboring tetrahedra. The corresponding energy changes are $\delta\!E_{\rm pair} = - \delta\!E_{\rm hole}=2\varepsilon_0-2\nu-C+C\big(\Phi_t-\Phi_{t'}\big)$ and $\delta\!E_{\rm mono}=\pm\big[2\nu-C\big(\Phi_t-\Phi_{t'}\big)\big]$, where $\Phi_t\equiv\sum_{t''\neq t,t'}q_{t''}/(q_{\rm m}r_{tt''})$ is the dimensionless Coulomb potential of the rest magnetic charges in the environment.

Neglecting the potential change $\Phi_t-\Phi_{t'}$, the energy scales for pair and monopole channels reduce to $\delta\!E_{\rm pair}^{(0)}=2\varepsilon_0-2\nu-C$ and $|\delta\!E_{\rm mono}^{(0)}|=2\nu$, respectively. Here only its absolute value matters as the kernel function $k^2(\delta\!E/T)$ is even in $\delta\!E$. We note $\delta\!E_{\rm pair}^{(0)}$ decreases while $|\delta\!E_{\rm mono}^{(0)}|$ increases as the field ramps up. At the CEP ($B_{\rm c}\simeq0.86$~T and $T_{\rm c}\simeq0.55$~K), these energy scales are $\delta\!E_{\rm pair}^{(0)}\simeq1.78$~K and $|\delta\!E_{\rm mono}^{(0)}|\simeq3.85$~K. The pair-channel kernel weight $k^2(\delta\!E_{\rm pair}^{(0)}/T_{\rm c})\simeq1.79$ far exceeds the monopole-channel value $k^2(\delta\!E_{\rm mono}^{(0)}/T_{\rm c})\simeq0.179$. This reduction, together with the depletion of free monopoles at low temperatures, strongly suppresses the monopole channel, as shown in Figs.~\ref{figm2}.

\begin{figure}[t]
\centering
\includegraphics[width=1.0\linewidth]{ 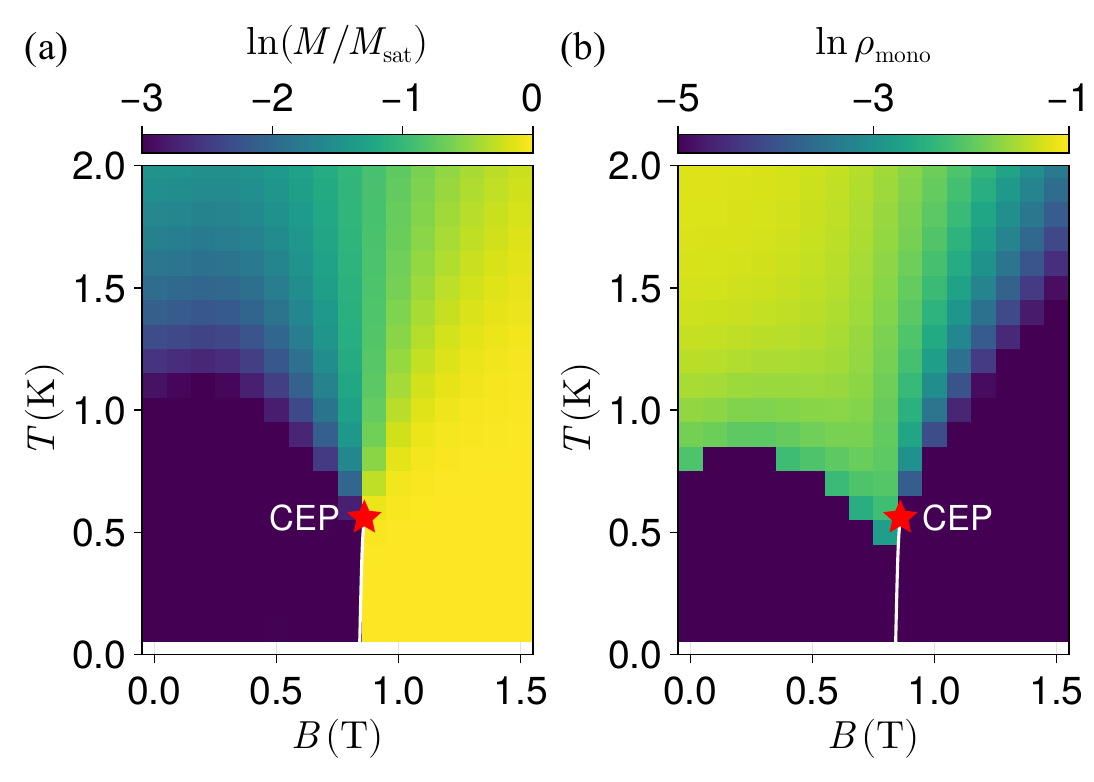}
\caption{(a) Contour plot of magnetization $M/M_{\rm sat}$ with $M_{\rm sat}$ the saturated magnetization.
(b) Free-monopole density $\rho_{\rm mono}=N_{\rm mono}/N_{\rm tetra}$, where $N_{\rm tetra}$ is the number of tetrahedra and $N_{\rm mono}$ is the number of free monopoles with no other monopoles on their nearest-neighbor tetrahedra.}
\label{figm1}
\end{figure}

\begin{figure}[t]
\centering
\includegraphics[width=1.0\linewidth]{ 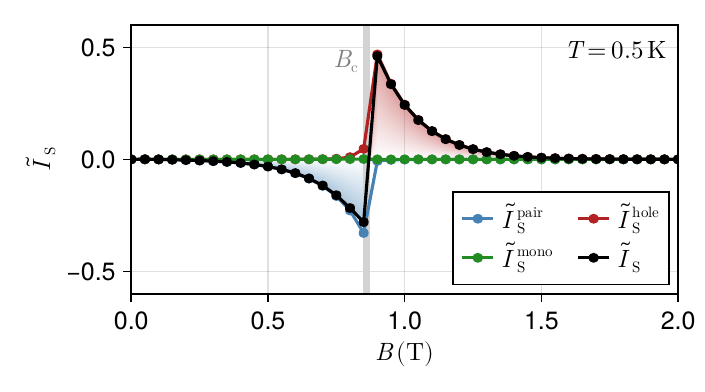}
\caption{Spin current $\tilde{I}_{\rm S}$ and its channel decomposition  below $T_{\rm c}\simeq 0.55$~K. The vertical gray line marks the critical field $B_{\rm c}$.}
\label{figm2}
\end{figure}

\begin{figure*}[t!]
\centering
\includegraphics[width=1.0\linewidth]{ 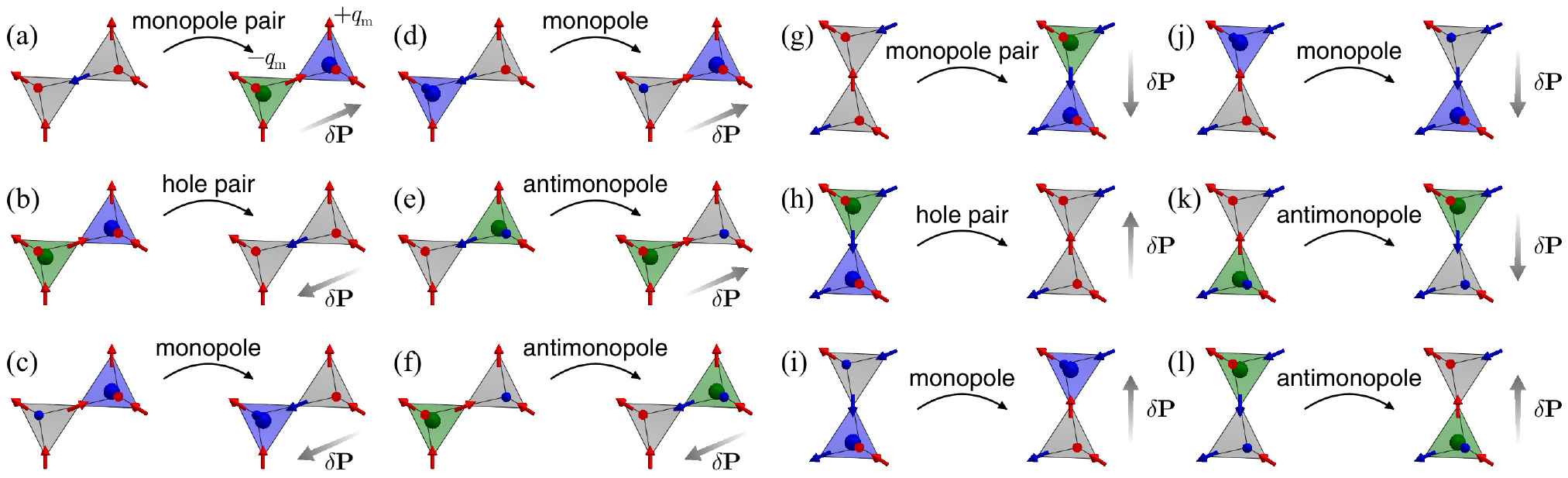}
\caption{All considered spin-flip processes and their corresponding polarization changes $\delta \textbf{P}$, with the monopole-pair creation, hole-pair creation, and free-monopole channels indicated by curved arrows. (a,b) Flipping a kagome spin shared by two tetrahedra creates a monopole-antimonopole pair and yields $\delta \textbf{P}$ along the [111] field, whereas hole-pair creation yields $\delta \textbf{P}$ opposite to the field. (g,h) For an apical spin, monopole-pair creation and hole-pair creation yield $\delta \textbf{P}$ opposite to and along the field, respectively. (c--f,i--l) Free-monopole hopping between neighboring tetrahedra for both monopoles and antimonopoles. Gray arrows denote $\delta \textbf{P}$.}
\label{figm3}
\end{figure*}

\textit{Monte Carlo calculations of spin currents.---}
We conduct Monte Carlo simulations of model Eq.~\eqref{Eq1} on periodic pyrochlore clusters of $N=16 \, L^3 = 16\times 12^3=27,648$ Ising spins. The long-range dipolar interaction is dealed using the standard Ewald summation method~\cite{denHertog2000PRL,Melko2004JPCM}, with the splitting parameter $\alpha L=6$, five shells of reciprocal-lattice vectors, and the conducting (tin-foil) boundary condition. Each Metropolis sweep consists of N spin-flip attempts, one for each spin. To maintain ergodicity within the ice-rule manifold at low temperatures, we perform one long-loop update after every ten such sweeps~\cite{Melko2004JPCM}. In this update, an ice-rule-preserving closed loop is generated by a symmetric stochastic walk and flipped collectively. The latter is conducted according to the Metropolis acceptance criterion based on the total energy change. Equilibration is assessed by monitoring the energy averaged over successive blocks of $500$ sweeps (5 bins, $100$ sweeps per bin) until its relative change between two adjacent blocks falls below $10^{-3}$. Measurements are then accumulated over $2000$ bins, amounting to $2\times 10^5$ sweeps in total. The statistical errors of all reported quantities are estimated by the jackknife method, with the number of effective bins set by the integrated autocorrelation time. The spin current in Eq.~\eqref{Eq3} is measured once per sweep, with a maximum absolute statistical error of approximately $10^{-4}$ across all calculations.

\textit{Free monopole density and spin current jump.---}
Figure~\ref{figm1} presents the magnetization $M/M_{\rm sat}$ and the free-monopole density $\rho_{\rm mono}$ in the $B$-$T$ plane. The magnetization $M/M_{\rm sat}$ shown in Fig.~\ref{figm1}(a) exhibits a discontinuous jump across the first-order metamagnetic transition below $T_{\rm c}$; while above $T_{\rm c}$, it evolves continuously through the supercritical crossover. The monopole density $\rho_{\rm mono}$ shown in Fig.~\ref{figm1}(b) decreases rapidly upon entering the kagome-ice regime.

Figure~\ref{figm2} presents the spin current at $T=0.5$~K, below the critical temperature $T_{\rm c}\simeq0.55$~K. The monopole-pair and hole-pair channels dominate the spin current, while the free-monopole channel is exponentially suppressed [Fig.~\ref{figm1}(b)]. The discontinuous jump in $\tilde{I}_{\rm S}$ at $B_{\rm c}$ marks the first-order metamagnetic transition between the kagome-ice and polarized phases, in contrast to the continuous supercritical crossover above $T_{\rm c}$.

\textit{Supercritical scaling near CEP.---}
For a first-order transition line with a CEP at critical temperature $T_{\rm c}$ and field $B_{\rm c}$, the conventional reduced temperature $t\equiv(T-T_{\rm c})/T_{\rm c}$ and magnetic field $h\equiv(B-B_{\rm c})/B_{\rm c}$ serve as the thermal and ordering scaling fields, respectively. Above $T_{\rm c}$, the spin current follows the scaling form in the supercritical regime, i.e.,
\begin{equation}
\tilde{I}_{\rm S}(h, t) = t^{\beta}\,\phi_I\!\left(h\,t^{-\beta-\gamma}\right).
\label{EqBare}
\end{equation}

For \dto, however, the first-order metamagnetic transition line between the kagome-ice and polarized phases has a small but finite slope. The scaling fields therefore are mixed: the ordering field $h'$ vanishes along the transition line, while the thermal field $t'$ measures the distance along it. Near the CEP, analyticity yields the linear relations~\cite{Anisimov2006PRL} $t' = t + b\,h + \mathcal{O}(t^2, th, h^2)$ and $h' = h + a\,t + \mathcal{O}(t^2, th, h^2)$, where higher-order terms give only subleading corrections to scaling and are thus neglected. By optimizing the spin-current data collapse in Fig.~\ref{fig4}(d), we obtain the mixing coefficients $a=-0.067$ and $b=0.106$, and find their small magnitudes consistent with the slight tilt of first-order line in the phase diagram. At leading order, the spin current thus obeys $\tilde{I}_{\rm S}=t'^{\beta}\phi_I\!\left(h'\,t'^{-\beta-\gamma}\right)$, as mentioned in the main text.

\end{document}